\documentclass[letterpaper,journal]{IEEEtran}

\usepackage{cite}
\usepackage{amsmath,amssymb,amsfonts}
\usepackage{graphicx}
\graphicspath{{assets/}}
\usepackage{textcomp}
\usepackage{xcolor}
\usepackage{url}
\usepackage{booktabs}
\usepackage{tcolorbox}\tcbset{boxsep=0.5mm, left=1mm, right=1mm, top=0.5mm, bottom=0.5mm, before skip=3pt, after skip=3pt}
\usepackage{xspace}
\usepackage{enumitem}
\usepackage[hidelinks]{hyperref}

\usepackage{multirow}

\usepackage{graphicx}
\usepackage{xcolor}
\usepackage{colortbl}

\usepackage{etoolbox}
\AtEndEnvironment{table}{\par\vspace{-8pt}}

\definecolor{rimAligned}{HTML}{B6D7A8}
\definecolor{rimMisaligned}{HTML}{EA9999}
\definecolor{rimPotential}{HTML}{F6B26B}
\definecolor{rimOther}{HTML}{9FC5E8}

\newcommand{\RqOne}{How prevalent are resolution misalignments between player expectations and developer decisions?}

\newcommand{\RqTwo}{What forms of resolution misalignment occur in video game bugs?}

\newcommand{\RqThree}{How do resolution misalignments vary across bug categories and game editions?}

\newcommand{\tool}{\textsc{Misfit}\xspace}

\def\BibTeX{{\rm B\kern-.05em{\sc i\kern-.025em b}\kern-.08em
    T\kern-.1667em\lower.7ex\hbox{E}\kern-.125emX}}

\begin{document}
\bstctlcite{IEEEexample:BSTcontrol}

\title{Agreeing to Disagree: A Case Study of Bug Resolution Misalignments in Minecraft}

\author{Nishad~Ahamed, Mahfuzur~Rahman~Emon, Mahtab~Nejati,
Masanari~Kondo, Yasutaka~Kamei, and Nimmi~Weeraddana%
\thanks{Nishad Ahamed, Mahfuzur Rahman Emon, and Nimmi Weeraddana
are with the Department of Computer Science, University of Calgary,
Calgary, AB, Canada (e-mail: mohomednawshadnishad@ucalgary.ca,
mahfuzurrahman.emon@ucalgary.ca, and nimmi.weeraddana@ucalgary.ca,
respectively).}%
\thanks{Mahtab Nejati is with the University of Waterloo,
Waterloo, ON, Canada (e-mail: mahtab.nejati@uwaterloo.ca).}%
\thanks{Masanari Kondo and Yasutaka Kamei are with Kyushu University,
Fukuoka, Japan (e-mail: kondo@ait.kyushu-u.ac.jp and
kamei@ait.kyushu-u.ac.jp, respectively).}}

\markboth{IEEE Transactions on Software Engineering}%
{Agreeing to Disagree: Bug Resolution Misalignments in Video Games}

\maketitle

\begin{abstract}

Not all bugs can or should be fixed, and not all bug fixes are welcomed by users. 
This is particularly evident in video games, where software quality is shaped not only by functional correctness but also by players' experiences.
Consequently, developer bug resolution decisions may conflict with player expectations, a phenomenon we refer to as \textit{resolution misalignment}. Understanding the prevalence and patterns of these misalignments is important for making informed bug resolution decisions and mitigating player dissatisfaction.

In this paper, we conduct an empirical case study of resolution misalignments in \textit{Minecraft}.
We curate 7,962 bug reports linked to 3,972 player feedback posts. We then infer player expectations from player posts and extract developer resolution decisions from bug reports.
To characterize resolution misalignments, we introduce the \textit{Resolution Intent Matrix}---the first framework for operationalizing alignment and misalignment between player expectations and developer resolution outcomes.
We find that player expectations conflict with developer decisions in 60.53\% of the 2,141 reports for which developers have decided whether to fix the bug and players have expressed a resolution preference.  
Of these, 90.28\% occur when developers decide not to fix
behaviours that players want fixed, while 9.72\% occur when developers fix behaviours that players want preserved or restored. 
Furthermore, 86.84\% of reports with suspended outcomes (e.g., Cannot reproduce) are associated with player requests for fixes, indicating potential resolution misalignments. We observe variation in resolution misalignment across
bug categories and game editions and propose \tool{}, an approach for inferring and predicting player expectations
to inform video game bug triage.

\end{abstract}

\begin{IEEEkeywords}
Video games, player feedback, bug resolution
\end{IEEEkeywords}

\section{Introduction}
\label{sec:introduction}

Bug resolution in video games presents unique challenges for developers, as software quality is shaped not only by functional correctness but also by players' experiences~\cite{politowski2021testingsurvey,truelove2021wellfix,lewis2010whatwentwrong,butt2023vgbt}. While some bugs negatively affect gameplay, others may become valued aspects of the player experience~\cite{bainbridge2007creative}. Therefore, deciding whether to fix a bug may not always be straightforward for developers.

Developers may decide not to fix a bug due to technical or operational factors such as the difficulty or risk of fixing it, its limited impact, and resource constraints.
For example, players reported severe lag in the PlayStation 3 version of \textit{The Elder Scrolls V: Skyrim}, where performance degraded during extended play and could eventually make the game difficult to continue.\footnote{\href{https://www.theguardian.com/technology/gamesblog/2011/nov/18/elder-scrolls-skyrim-ps3-problems}{www.theguardian.com/technology/gamesblog/2011/nov/18/elder-scrolls-skyrim-ps3-problems}} 
Developers highlighted the difficulty of resolving this bug, as its manifestation depended on players' accumulated in-game actions and runtime state, requiring developers to examine affected players' saved games to diagnose the issue.\footnote{\href{https://www.shacknews.com/article/72522/bethesda-explains-skyrims-ps3-problems}{www.shacknews.com/article/72522/bethesda-explains-skyrims-ps3-problems}} 
Conversely, developers may be tempted to fix certain bugs that players perceive as useful gameplay strategies (e.g., speedrunning exploits), enjoyable quirks, or otherwise valued aspects of the player experience~\cite{bainbridge2007creative}.
For example, the Backward Long Jump glitch in \textit{Super Mario 64} allows players to exploit unintended movement physics to bypass progression requirements and complete the game faster~\cite{forward2024super}.

When developer resolution decisions conflict with player expectations, we refer to such disagreements as \textit{resolution misalignments}.
Prior work shows that game updates and patches can alter player behaviour and game balance~\cite{zhang2022patches,he2021patches}, and changes that conflict with player expectations can trigger dissatisfaction and review-bombing campaigns~\cite{coronado2024reviewbombing}. 
However, despite the importance of player feedback in game development, there is limited systematic evidence about the prevalence of  \textit{resolution misalignments} between developer decisions and player expectations, the forms they take, and under what circumstances they occur. A systematic understanding of these misalignments could help developers anticipate potential conflicts with player expectations during bug triage.

In this paper, we introduce the \textit{Resolution Intent Matrix}: the first framework for operationalizing alignment and misalignment between player expectations and developer resolution outcomes.
By using this framework, we conduct an empirical case study of \textit{resolution misalignments} in \textit{Minecraft}, a popular, live service game with an active player community and publicly accessible issue-tracking and feedback platforms. 
We curate a dataset linking 7,962 bug reports from Mojira, the 
official \textit{Minecraft} bug tracker,\footnote{\label{fn:mojira}\href{https://bugs.mojang.com/}{\nolinkurl{bugs.mojang.com/}}}
to 3,972 posts from the official player feedback portal.\footnote{\label{fn:minecraft-feedback}\href{https://feedback.minecraft.net/}{\nolinkurl{feedback.minecraft.net/}}}
We extract developer resolution outcomes from bug reports and 
infer player expectations (i.e., fix, preserve, or revert) 
from feedback posts.
We then use this dataset to address the following research questions (RQs):

\textbf{RQ1: (Prevalence) \RqOne}
\underline{\textit{Motivation}}.
Understanding the prevalence of resolution misalignments is necessary to determine whether conflicts between player expectations and developer decisions are isolated incidents or a recurring phenomenon in game bug resolution.
Frequent misalignments would highlight the importance of considering player expectations when resolving bugs. 
\underline{\textit{Results}}.
We find that resolution misalignments occur in 60.53\% 
of 2,141 bug reports with definitive outcomes (i.e., \textit{Fixed} or \textit{Not fixed}) and expressed player expectations, i.e., confirmed misalignments. 
Of the 5,751 bug reports with non-definitive outcomes (e.g., \textit{Suspended} due to inability to reproduce), 4,994 (86.84\%) are related to player posts that request fixes, indicating potential misalignments.

\textbf{RQ2: (Forms) \RqTwo}
\underline{\textit{Motivation}}.
Understanding the different forms of resolution misalignment helps developers recognize not only the bugs that players want fixed but also those that players value and wish to preserve or restore. 
\underline{\textit{Results}}.
Among bug reports with definitive outcomes, in 90.28\% of misalignments (1,170 reports), players expect a fix, but the recorded developer outcome is \textit{Not fixed}. We refer to these misalignments as \textit{Ignored} cases.
Of these, 95.38\% are recorded as \textit{Works as intended}. 
In the remaining 9.72\% of misalignments (126 reports), developers' fix conflicts with players' expectations to preserve or restore a behaviour, i.e., \textit{Overruled}.
For example, restoration requests account for 96.03\% of \textit{Overruled} cases. 
On the other hand, among bug reports with non-definitive outcomes, over 85\% of reports in each \textit{Suspended} class (e.g., \textit{Cannot reproduce}) are associated with player posts that request fixes. 
An analysis of such cases shows that investigations may end due to missing information, reproduction difficulties, or issues that stop occurring.

\textbf{RQ3: (Context) \RqThree}
\underline{\textit{Motivation}}.
Comparing misalignments across bug categories~\cite{butt2023vgbt} and game editions (Java and Bedrock) helps identify where player expectations and developers’ resolution decisions diverge more frequently.
\underline{\textit{Results}}.
Although \textit{Game balance} bugs account for only 4.35\% of the bug reports, they exhibit a higher confirmed misalignment rate (68.93\%) than the two most common bug categories: \textit{Non-temporal} (61.13\%) and \textit{Implementation response} (59.26\%).
Potential misalignments are most prevalent among \textit{Crash} and \textit{Network} reports, with 88.75\% of these reports receiving non-definitive outcomes despite players expecting fixes.
Furthermore, across game editions, confirmed resolution misalignments are more prevalent in Java (62.87\%) than in Bedrock (57.09\%), whereas potential misalignments occur in  51.73\% and 70.22\%  of bug reports in Java and Bedrock, respectively. 
Among bug reports with non-definitive outcomes, 70.91\% in Bedrock have an \textit{Incomplete} status, while 56.77\% in Java have an \textit{Awaiting response} status.

The prevalence of resolution misalignments suggests an opportunity for triage support that helps developers account for player expectations before finalizing resolution decisions.
To this end, we propose \tool{}, an approach for detecting potential resolution misalignments using player feedback and bug tracker data.
Our paper makes the following contributions:
\begin{itemize}[leftmargin=1em]
\item We introduce the notion of \textit{resolution misalignment} in video game bugs and propose the \textit{Resolution Intent Matrix}, the first framework for operationalizing alignment and misalignment between player expectations and developer bug-resolution decisions.
\item We conduct the first empirical analysis of resolution
misalignment in video game bug reports, using 7,962
\textit{Minecraft} bug reports to examine the prevalence,
forms, and context of resolution misalignments.
\item We propose \tool, the first approach for inferring and predicting player expectations during triage to help developers anticipate potential resolution misalignment.\footnote{\href{https://doi.org/10.5281/zenodo.21102619}{\nolinkurl{https://doi.org/10.5281/zenodo.21102619}}\label{fn:data}}
\end{itemize}
\section{Video Game Bugs in the Wild}
\label{sec:background}

This section provides background on how bugs are perceived in video games and reviews existing taxonomies to establish a player-oriented definition of bugs.

\textbf{Notion of a Bug in Video Games:} Although software bugs are generally viewed as undesirable behaviours to be resolved during software maintenance and evolution, video game bugs are more nuanced.
Unlike users of other software systems, such as web applications or operating systems, players are concerned not only with functional correctness, but also with gameplay experience~\cite{politowski2021testingsurvey,pascarella2018video}. 
For example, \textit{Minecraft} players have reported baby animals failing to follow adults as a bug; even though such behavior does not break core gameplay, it affects the emotional believability of the game~world.\footnote{\href{https://bugs.mojang.com/browse/MC-185516}{bugs.mojang.com/browse/MC-185516}}
In~this study, we adopt a player-oriented perspective when defining~video game bugs. 
\textit{We consider not only traditional software bugs that cause faulty behaviour or crashes, but also defects that negatively impact player enjoyment and experience (i.e., immersion, progression, fairness, or creativity) as bugs.}

\textbf{Taxonomies of Video Game Bugs:} To understand what constitutes a bug from a player-oriented perspective, we examine existing taxonomies of video game bugs. However, neither general software bug taxonomies~\cite{ieee1044-2009} nor practitioner-oriented game bug taxonomies~\cite{istqb2024ctgame,truelove2021wellfix} fully capture how players perceive and experience game bugs.
To capture the player-oriented perspective, prior studies have proposed  categorizations of game bugs~\cite{butt2023vgbt,lewis2010whatwentwrong}. 
For example, Lewis et al. proposed one of the earliest taxonomies tailored to video games, classifying bugs according to what players directly observe and experience~\cite{lewis2010whatwentwrong}. 
Their taxonomy 
includes categories such as object out of bounds, invalid graphical representation, and invalid value change.
Butt et al.'s~\cite{butt2023vgbt} Video Game Bug Taxonomy, i.e., VGBT, consolidated Lewis et al.'s taxonomy~\cite{lewis2010whatwentwrong} and synthesized evidence from prior empirical studies of game crashes,  update notes, and game-development problems~\cite{lin2017gamecrashes,truelove2021wellfix,politowski2020dataset}, and compiled eight high-level bug categories:
game balance issues (i.e., extremely difficult/easy), implementation response faults (i.e., incorrect responses), network issues, sound issues, temporal issues (e.g., fast or slow responses), unexpected crashes, navigational problems, and non-temporal faults (e.g., artificial stupidity and non-player character bugs).
\textit{In this study, we use VGBT to operationalize our player-oriented definition of video game bugs and distinguish bug-related player posts from other player feedback.}

\section{Resolution Intent Matrix}

In this section, we discuss how player expectations and developer decisions may align or diverge during bug resolution. We then introduce the \textit{Resolution Intent Matrix} to characterize these alignments and misalignments.

\subsection{Divergent Views on Bug Resolution in Video Games}
\label{sec:examples}

Players' expectations of bug resolution may depend on how a bug affects their gameplay experience.
Developers, on the other hand, may consider additional factors such as fix effort, technical constraints, and game design goals when deciding whether to fix a bug~\cite{truelove2021wellfix}.
Consequently, player expectations and developer resolution decisions may not always align.
Below, we conceptualize five possible scenarios of alignment, confirmed misalignment, and potential misalignment, illustrating each with real-world examples.

\textit{\textbf{Scenario 1 (Aligned fix): An alignment in which developers and the players agree that a bug is detrimental and should be resolved.}}
For example, the 2013 launch of \textit{SimCity} was affected by server-architecture flaws that prevented users from logging in or saving progress, triggering widespread player dissatisfaction.\footnote{\href{https://www.ea.com/news/simcity-with-offline-play-now-available}{\nolinkurl{www.ea.com/news/simcity-with-offline-play-now-available}}} This prompted the development team to prioritize stabilizing the architecture, providing a hot fix.

\textit{\textbf{Scenario 2 (Overruled): A confirmed 
misalignment in which players expect a bug to be 
preserved, but developers decide to fix it.}}
For example, \textit{Minecraft}'s Far Lands resulted from floating-point precision errors in world generation, producing distorted terrain far from the origin.\footnote{\href{https://feedback.minecraft.net/hc/en-us/community/posts/360070062572}{\nolinkurl{feedback.minecraft.net/hc/en-us/community/posts/360070062572}}} Although developers fixed it, players continued to request its return, arguing that it added mystery and discovery.

\textit{\textbf{Scenario 3 (Aligned no-fix): An alignment 
in which players and developers agree that a bug 
should be preserved.}}
For example, rocket jumping, popularized in \textit{Doom} and refined in \textit{Quake}, emerged from an unintended interaction between explosive knockback and player physics. Despite originating as a bug, it became a defining movement mechanic in first-person shooters afterwards.

\textit{\textbf{Scenario 4 (Ignored): A confirmed 
misalignment in which players expect a bug to be fixed, 
but developers decide not to fix it.}}
For example, \textit{Fallout 76} players criticized persistent inventory and item-duplication bugs across updates.\footnote{\href{https://www.reddit.com/r/fo76/comments/a3aax2/urgent_need_rollback_or_remove_dup_all_item/}{www.reddit.com/r/fo76/comments/a3aax2}}
\textit{Minecraft} Bedrock players expressed frustration that horses and donkeys could no longer enter boats, while the behaviour was treated as working as intended by developers.\footnote{\href{https://bugs.mojang.com/browse/MCPE-170011}{\nolinkurl{bugs.mojang.com/browse/MCPE-170011}}\label{fn:frustration}} 

\textit{\textbf{Scenario 5 (Potential misalignment):
A misalignment in which players expect a bug 
to be fixed, but developers do not reach a definitive 
resolution decision.}} For example, \textit{Minecraft} players requested a fix for adjacent minecart rails breaking when a piston moves the middle rail.\footnote{\href{https://feedback.minecraft.net/hc/en-us/community/posts/360074513791}{\nolinkurl{feedback.minecraft.net/hc/en-us/community/posts/360074513791}}}
Developers requested steps to reproduce, but received no response for approximately three months. The report was then closed as \textit{Incomplete}.\footnote{\href{https://bugs.mojang.com/browse/MCPE/issues/MCPE-84601}{\nolinkurl{bugs.mojang.com/browse/MCPE/issues/MCPE-84601}}}

These scenarios show that bug-fix desirability may be subjective. 
To the best of our knowledge, how player and developer perceptions align or diverge remains unexplored.

\subsection{Resolution Intent Matrix for Video Game Bugs}
\label{sec:intent-matrix}

To operationalize the resolution alignments and misalignments, we introduce the \textit{Resolution Intent Matrix} (Fig.~\ref{fig:intent-matrix}), organizing player expectations and developer decisions into a $3 \times 3$ matrix.
This matrix combines two dimensions. 
The columns correspond to three developer outcomes: \textit{Fixed}, \textit{Not fixed}, and \textit{Suspended}.
Each row corresponds to a player's expressed expectation: \textit{Expected to fix}, \textit{Expected to preserve}, and
\textit{Not mentioned}. 
The five scenarios discussed in Section~\ref{sec:examples} represent two forms of alignment (\textit{Aligned fix} and \textit{Aligned no-fix}), two forms of confirmed misalignment (\textit{Ignored} and \textit{Overruled}), and \textit{Potential misalignment}.
The bottom row covers cases where the player has voiced no public stance in online forums regarding expectations for a  bug.  
Thus, a fix of such a bug can be an \emph{Unanticipated Fix}, and ignoring such a bug by developers is a \emph{Silent Pass}.

\begin{figure}[t]
\centering
\small
\setlength{\tabcolsep}{6pt}

\newcommand{\rimcell}[2][c]{%
  \raisebox{\dimexpr(\depth-\height)/2\relax}%
    [\dimexpr(\height+\depth)/2+4pt\relax]%
    [\dimexpr(\height+\depth)/2+4pt\relax]%
    {\shortstack[#1]{#2}}%
}

\resizebox{0.97\columnwidth}{!}{%
\begin{tabular}{|l|c|c|c|}
\multicolumn{1}{c}{} &
\multicolumn{3}{c}{\rimcell{\textbf{Recorded developer outcome}}} \\
\hline
\cellcolor{black}\rimcell[l]{\textcolor{white}{\textbf{Player expectation}}}
& \cellcolor{black}\rimcell{\textcolor{white}{\textbf{Fixed}}}
& \cellcolor{black}\rimcell{\textcolor{white}{\textbf{Not fixed}}}
& \cellcolor{black}\rimcell{\textcolor{white}{\textbf{Suspended}}} \\
\hline
\rimcell[l]{\textbf{Expected to fix}}
& \cellcolor{rimAligned}\rimcell{Aligned fix}
& \cellcolor{rimMisaligned}\rimcell{Ignored}
& \cellcolor{rimPotential}\rimcell{Potential\\misalignment} \\
\hline
\rimcell[l]{\textbf{Expected to preserve}}
& \cellcolor{rimMisaligned}\rimcell{Overruled}
& \cellcolor{rimAligned}\rimcell{Aligned no-fix}
& \cellcolor{rimOther}\rimcell{Silent pass} \\
\hline
\rimcell[l]{\textbf{Not mentioned}}
& \cellcolor{rimOther}\rimcell{Unanticipated fix}
& \cellcolor{rimOther}\rimcell{Silent pass}
& \cellcolor{rimOther}\rimcell{Silent pass} \\
\hline
\end{tabular}%
}
\caption{Resolution Intent Matrix.}
\label{fig:intent-matrix}
\end{figure}

\section{Study Design}
\label{sec:study-design}

\begin{figure*}[t]
\centering
\includegraphics[
    height=0.15\textheight,
    width=0.99\textwidth,
    keepaspectratio,
    trim=0 0 0 0,
    clip
]{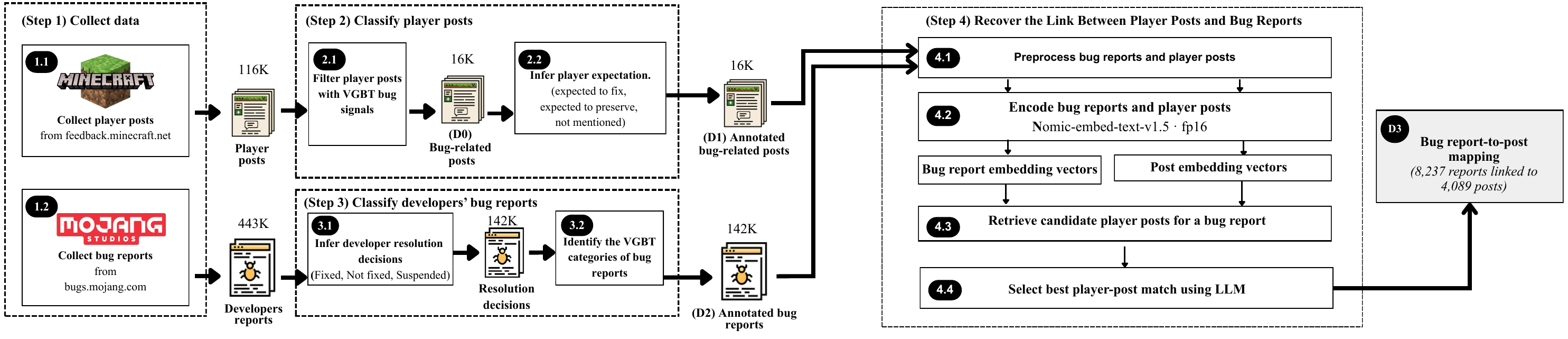}
\caption{An Overview of Our Study Design.}
\label{fig:study-design}
\vspace{-1.5em}
\end{figure*}

To understand and characterize misalignments between developer decisions and player expectations regarding bug resolution, we conduct an empirical case study of \textit{Minecraft}, an open-world sandbox game developed and maintained by Mojang Studios.\footnote{\href{https://www.minecraft.net/}{\nolinkurl{www.minecraft.net/}}}
It is regularly updated across two editions, Java and Bedrock, and provides publicly available data through separate platforms for player discussions in a feedback forum\textsuperscript{\ref{fn:minecraft-feedback}} and developers' bug reports in the  Mojira bug tracker,\textsuperscript{\ref{fn:mojira}} making it a suitable subject for our empirical study. 
\textit{Minecraft} has also been used in prior research on video game testing~\cite{chen2025openworld} and debugging~\cite{yapagci2025bugcraft}. Fig.~\ref{fig:study-design} provides an overview of our study design. Below, we describe each step in detail.

\subsection{\textbf{(Step 1) Collect Data}}
\label{sec:dc}

We collect player posts (Step~1.1) and bug reports (Step~1.2). Below, we describe each process.

\subsubsection*{\textbf{(Step 1.1) Collect player posts}}
We collect posts from the official \textit{Minecraft} player feedback forum,\textsuperscript{\ref{fn:minecraft-feedback}} where players request help, report issues, and suggest improvements. We use its REST API\footnote{\href{https://developer.zendesk.com/api-reference/help_center/help-center-api/posts/}{\nolinkurl{developer.zendesk.com/api-reference/help_center/help-center-api/posts/}}} to retrieve the title, body, author, timestamp, and comments of each post. We collect posts from all topics, covering the period up to Dec 2025. This process yields a dataset of 116,128 unique player posts.

\subsubsection*{\textbf{(Step 1.2) Collect bug reports}} 
We collect bug reports for both editions of the game from Mojira,\textsuperscript{\ref{fn:mojira}} \textit{Minecraft's} official Jira-based bug tracker, through  JQL search endpoints of its REST API.
For each report, we retrieve the issue key, title, description, resolution, comments, and the project key (i.e., \texttt{MC} or \texttt{MCPE} for the Java and Bedrock editions, respectively). 
In total, we obtain 443,718 unique bug reports created up until the end of 2025 across both editions.

\subsection{\textbf{(Step 2) Classify player posts}}
\label{sec:rq1-pipeline}
Not every player post describes a bug; some posts ask gameplay questions, request features, or contribute to general discussion.
Thus, we distinguish bug-related posts from others (Step~2.1), and infer player expectations in them (Step~2.2).
Following prior work~\cite{hou2024llmse,wang2024prompt,he2026llm,ahmed2025can,yapagci2025bugcraft}, we scale both tasks using LLMs, guided by manually established classification guidelines and ground-truth labels.
Below, we detail the approach. 

\subsubsection*{\textbf{(Step 2.1) Identify Player Posts with Bug Signals}}
We use the eight categories of VGBT~\cite{butt2023vgbt} as a reference when developing our classification guidelines for identifying bug signals in player posts.
We define a  bug signal as a description of a perceived malfunction, inconsistency, or other problem with an existing game behaviour that affects the player's experience.
For example, ``Placing blocks is weird'' describes an unexpected game behaviour in which the game pushes the player aside when they attempt to place a block where they are standing instead of preventing the placement.\footnote{\href{https://feedback.minecraft.net/hc/en-us/community/posts/360023251151}{feedback.minecraft.net/hc/en-us/community/posts/360023251151}}
This is consistent with the \textit{Implementation Response} category in VGBT.
We therefore classify this post as bug-related, i.e., containing a bug signal.
We exclude feature requests, suggestions for new content, requests for gameplay advice, and general discussions that do not describe a problem with existing game behaviour.
For example, ``Fishing updated idea'' proposes new fish types and tools, and is thus classified as non-bug-related.

To establish  classification guidelines, 
we conduct manual closed-coding~\cite{krippendorff2018content}.
Two annotators independently examine a random sample of 400 player posts in batches of 50 to determine whether each post contains a bug signal according to the VGBT-informed guidelines.
This sample provides a statistical basis for developing classification guidelines, exceeding the minimum sample size of 385 required for a 95\% confidence level and a five-percentage-point margin of error.
After each batch, the annotators discuss disagreements and ambiguous cases and reach a consensus on each post's classification.
These discussions inform the development and refinement of the classification guidelines.
After annotating all 400 posts, the annotators finalize the classification guidelines. The consensus annotations identify 254 of the 400 posts as bug-related.
All coding guidelines are available in our replication
package.\textsuperscript{\ref{fn:data}}

Following prior software-engineering studies that use LLMs for large-scale text classification~\cite{hou2024llmse,wang2024prompt,he2026llm,ahmed2025can,yapagci2025bugcraft}, we use our manually established classification guidelines to construct a prompt. The first part defines a bug signal and specifies the criteria for distinguishing bug-related posts from other player feedback. 
The second part provides labelled examples following a few-shot approach~\cite{brown2020language,ahmed2025can}. Following prior work that constructs examples for few-shot prompting~\cite{vancan2025onesize,sivakumar2025bias}, the first author constructs these synthetic examples based on the classification guidelines to demonstrate the distinction between bug-related and non-bug-related posts and clarify ambiguous cases. 
The second author independently validates all examples against the classification guidelines and finds no discrepancies.

The third part of the prompt provides the title and body of each player post and instructs the LLM to determine whether the post contains a bug signal. The prompt asks the LLM to return a binary label (\textit{Yes} or \textit{No}) and a short justification.
The prompt is available in our Online Appendix.\textsuperscript{\ref{fn:data}} Of the 116,128 player posts, we identify 16,414 as bug-related and retain them for player expectation inference in Step~2.2.

\subsubsection*{\textbf{Validation}}
To assess the reliability of the annotations in determining whether a player post is bug-related according to our definition of a game bug, we follow prior work on LLM-based annotation~\cite{ahmed2025can,baltes2026guidelines} and measure human--human, model--human, and model--model agreement using Cohen's $\kappa$~\cite{cohen1960coefficient}.
For human--human agreement, we compare the labels assigned by the two annotators before resolving disagreements, yielding a Cohen's $\kappa$ value of 0.721.
For model--human agreement, we use two LLMs (\texttt{GPT-4o-mini} and \texttt{GPT-5.4-mini}) and compare the labels assigned by each LLM against the 400 ground-truth labels, yielding Cohen's $\kappa$ values of 0.761 and 0.742, respectively.
Note that we set \texttt{temperature=0} and \texttt{seed=42} to reduce variation across runs.
For model--model agreement, we compare the labels assigned by the two LLMs to the same posts, yielding a $\kappa$ of 0.802.
Given \texttt{GPT-4o-mini}'s higher agreement with the human consensus labels, we use it to annotate the entire corpus of player posts.

\subsubsection*{\textbf{(Step 2.2) Infer player expectations of bug-related player posts}} Given a bug-related post, \textit{we define player expectation as the resolution preference expressed by the author of the post.} 
Below, we describe the three
main categories:
\begin{itemize}
    \item \textit{Expected to fix:} The author explicitly or implicitly expresses that the issue should be corrected by the developers. For example, in the post titled ``Bug Fixes Before Anything,'' the author asks for an update dedicated to resolving parity-related bugs before adding new features.\footnote{\href{https://feedback.minecraft.net/hc/en-us/community/posts/13163642403341}{feedback.minecraft.net/hc/en-us/community/posts/13163642403341}}

    \item \textit{Expected to preserve:} The author wants developers to keep an existing behaviour  or restore a buggy behaviour that a fix changed or removed. For example, in the post titled ``Please bring back the colourful wolves command,'' the author asks developers to restore a command that allowed players to create coloured wolves.\footnote{\href{https://feedback.minecraft.net/hc/en-us/community/posts/8309548166157}{\nolinkurl{feedback.minecraft.net/hc/en-us/community/posts/8309548166157}}} This request is \textit{Reactive} (i.e., \textit{Expected to revert}) because the author asks developers to revert an existing fix. In contrast, \textit{Proactive}  expectations (i.e., \textit{Expected not to fix}) occur when players ask developers not to fix a behaviour.

    \item \textit{Not mentioned:}  We use this label when we cannot judge whether the author of the post wants the reported behaviour fixed, kept, or restored. For example, in the post titled ``The fishing rod followed the other player's head movement while fishing,'' the author reports the issue on PlayStation and asks whether others have seen it.\footnote{\href{https://feedback.minecraft.net/hc/en-us/community/posts/40990945592077}{\nolinkurl{feedback.minecraft.net/hc/en-us/community/posts/40990945592077}}}
\end{itemize}

In parallel with the manual annotation process described in Step~2.1, the two annotators independently assign one of four labels to each post they identify as bug-related: \textit{Expected to fix}, \textit{Expected to revert}, \textit{Expected not to fix}, and \textit{Not mentioned}. After each batch, they resolve disagreements and refine the classification guidelines.
This process yields consensus labels for 254 bug-related posts.
As in Step~2.1, the first author uses the finalized guidelines to construct the LLM prompt for
inferring player expectations. The second author independently validates the few-shot examples and does not find any discrepancies.

\subsubsection*{\textbf{Validation}}
Following the validation procedure in Step~2.1, we assess human--human, model--human, and model--model agreement on the 254 bug-related posts using Cohen's $\kappa$.
For human--human agreement, we obtain a Cohen's $\kappa$ value of 0.654.
For model--human agreement, \texttt{GPT-4o-mini} and \texttt{GPT-5.4-mini} achieve Cohen's $\kappa$ values of 0.765 and 0.750, respectively.
For model--model agreement, we obtain a $\kappa$ of 0.731.
Given \texttt{GPT-4o-mini}'s higher agreement with the human consensus labels, we use it to infer player expectations for all bug-related posts identified in Step~2.1.

\subsubsection*{\textbf{(D1) Annotated bug-related posts}}
Step~2 yields 16,414 bug-related player posts with inferred player expectations. 

\subsection{\textbf{(Step 3) Classify Developers' Bug Reports}}
\label{sec:rq2-pipeline}
We group Mojira bug reports by their recorded resolution and assign each retained report a VGBT category.

\subsubsection*{\textbf{(Step 3.1) Infer developer resolution decisions}}
Bug reports may receive resolution labels such as \textit{Open}, \textit{Fixed}, \textit{Duplicate}, \textit{Works as intended}, \textit{Won't fix}, \textit{Cannot reproduce}, \textit{Incomplete}, \textit{Awaiting response}, or \textit{Invalid}.
We exclude reports with the \textit{Open}, \textit{Duplicate}, or \textit{Invalid} status.
This leaves 142,404 of the 443,718 collected bug reports.
Among the remaining statuses, \textit{Fixed} indicates that developers have corrected the reported behaviour.
Next, \textit{Works as intended} and \textit{Won't fix} indicate that developers consider the reported behaviour intentional or have decided not to fix it, respectively.
We group both statuses under \textit{Not fixed}, as they reflect a decision to leave the reported behaviour unchanged.
We consider the \textit{Fixed} and \textit{Not fixed} statuses as definitive resolution outcomes.
Lastly, we group the remaining resolution outcomes, i.e., \textit{Cannot reproduce}, \textit{Incomplete}, and \textit{Awaiting response}, as \textit{Suspended} outcomes because they may represent either resolved or unresolved issues without a definitive indication of whether the reported behaviour has been corrected.

\subsubsection*{\textbf{(Step 3.2) Identify the VGBT categories of bug reports}}
Following a similar manual coding approach to Step~2.1, two annotators independently classify a random sample of 400 bug reports in batches of 50 using the VGBT categories.
After each batch, they resolve disagreements and establish the classification guidelines.
This process yields 400 ground-truth labels.
The first author uses the finalized guidelines to construct an LLM prompt that instructs the LLM to assign the VGBT category that best describes a given bug report. The second author independently validates the few-shot examples.

\subsubsection*{\textbf{Validation}}
Following the validation procedure in Steps~2.1 and 2.2, we assess human--human, model--human, and model--model agreement on the 400 bug reports using Cohen's $\kappa$.
For human--human agreement, we obtain a Cohen's $\kappa$ of 0.725. For model–-human agreement, \texttt{GPT-4o-mini} and \texttt{GPT-5.4-mini} achieve Cohen's $\kappa$ values of 0.732 and 0.704, respectively, both indicating substantial agreement~\cite{landis1977agreement}. For model–model agreement, we obtain a $\kappa$ of 0.721.
Given the difference in agreement for this task and the higher agreement of \texttt{GPT-4o-mini} in Steps~2.1 and~2.2, we retain \texttt{GPT-4o-mini} to assign VGBT categories to the bug reports.

\subsubsection*{\textbf{(D2) Annotated bug reports}}
Step~3 yields 142,404 annotated bug reports. Each report has a VGBT category and a resolution outcome (\textit{Fixed}, \textit{Not fixed}, or \textit{Suspended}).

\subsection{\textbf{(Step 4) Map Players' Posts to Bug Reports}}
\label{sec:rq3-pipeline}

To compare players' expectations with developer outcomes, we map annotated bug-related posts in D1 to annotated bug reports in D2. Following prior work on matching app reviews with bug reports~\cite{haring2021automatically}, we frame this mapping as an information retrieval task. Since player posts are written from a player perspective and bug reports are more structured and technical, we retrieve the best-matching player posts for each~bug~report.

\subsubsection*{\textbf{(Step 4.1) Preprocess bug reports and player posts}}
For each player post in the D1 dataset, we remove HTML tags and extract the title, description, and first three comments. For each bug report in D2, we join its summary, description, and first three comments into a single text representation.

\subsubsection*{\textbf{(Step 4.2) Encode Bug Reports and Player Posts}}

To compare player posts with bug reports, we represent both in a shared vector space. 
To do so, we use the \texttt{nomic-embed-text-v1.5}~\cite{nussbaum2024nomic,kusupati2022matryoshka} embedding model.\footnote{Since retrieval performance can vary across tasks and domains~\cite{muennighoff2023mteb,thakur2021beir}, we evaluate three more embeddings, i.e., \texttt{bge-m3}~\cite{chen2024m3embedding,muennighoff2023mteb}, \texttt{arctic-1}, and \texttt{mpnet}. 
The results are largely consistent across models and are reported in our Online Appendix.}

\subsubsection*{\textbf{(Step 4.3) Retrieve Candidate Player Posts via Similarity Threshold}}
To identify likely mappings, we use Approximate Nearest-Neighbor retrieval based on Hierarchical Navigable Small World graphs (\texttt{ANN-HNSW})~\cite{malkov2020hnsw}, a widely used vector-search method that efficiently retrieves similar texts without exhaustively comparing each bug report against all player posts~\cite{aumuller2020annbenchmarks}.
Following prior bug-report retrieval work~\cite{rocha2016similarbugs}, we set the similarity threshold to $0.8$ to filter out weak candidate links and retain only high-confidence candidate bug report--player post mappings. We retain a candidate mapping pair only if the player post was published on or after the creation date of the corresponding bug report.

\subsubsection*{\textbf{(Step 4.4) Select Best-Matching Player Posts Using an LLM}}
To verify and select the best-matching candidate(s), we use \texttt{GPT-4o-mini} with a structured prompt. 
The prompt presents the bug report alongside the candidate posts retrieved in Step~4.3 and asks the model to identify which candidates, if any, describe the same defect.
The decision should be based on the affected behaviour, observed symptoms, triggering conditions, and gameplay context. 
This process yields 8,237 bug reports mapped to 4,089 player posts.

\subsubsection*{\textbf{Validation}}
We draw a sample of 94 of these bug reports, spanning  184 player posts. 
Two authors independently annotate whether each bug report--player post mapping is valid. 
They then resolve disagreements through discussion, yielding the ground-truth mapping dataset. Among the 184 sampled pairs, 85.3\% are valid mappings.

\subsubsection*{\textbf{(D3) Dataset of Report-to-Post Mappings}}
By the end of Step~4, we map 8,237 bug reports to 4,089 unique player posts, forming dataset~D3.
\section{Study Results}
\label{sec:results}


\subsection*{\textbf{RQ1 (Prevalence)} \RqOne}
\label{sec:results-rq1}

\noindent\textbf{Approach.}
We use the \textit{Resolution Intent Matrix}
(Section~\ref{sec:intent-matrix}) to compare the player expectation for each bug report with its recorded resolution outcome.
We begin with the 8,237 bug reports in D3 dataset and their linked player posts (Section~\ref{sec:rq3-pipeline}).
For each bug report, we determine the player expectation through majority voting across the expectation labels of its linked player posts.
We exclude 275 bug reports for which two or more labels tie for the highest number of votes, leaving 7,962 reports for analysis.
We first examine the prevalence of confirmed resolution misalignment among bug reports with a definitive outcome (\textit{Fixed} or \textit{Not fixed}) and an expressed player expectation (\textit{Expected to fix} or \textit{Expected to preserve}), i.e., confirmed misalignments.
We then examine the prevalence of potential resolution misalignments among bug reports with \textit{Suspended} outcomes, i.e., \textit{Cannot reproduce}, \textit{Incomplete}, or \textit{Awaiting response}. 

\vspace{0.25em}
\noindent\textbf{Results.}
Table~\ref{tab:rq1-full-matrix} summarizes player
expectations by resolution outcomes for
7,962 matched bug reports.
Among these, 2,141 reports (26.89\%) have both a
definitive outcome and an expressed player expectation. 
Another 70
reports have a definitive outcome and the expectation label
\textit{Not mentioned}. The remaining 5,751 reports have
\textit{Suspended} outcomes. 

\begin{table}[t]
\centering
\caption{Resolution Intent Matrix for matched bug reports.}
\label{tab:rq1-full-matrix}

\small
\renewcommand{\arraystretch}{1.2}
\setlength{\tabcolsep}{4pt}

\resizebox{\columnwidth}{!}{%
\begin{tabular}{@{}lcccc@{}}
\toprule
& \multicolumn{3}{c}{\textbf{Recorded developer outcome}} & \\
\cmidrule(lr){2-4}
\textbf{Player expectation}
& \textbf{Fixed}
& \textbf{Not fixed}
& \textbf{Suspended}
& \textbf{Total} \\
\midrule
Expected to fix
& \cellcolor{rimAligned!25!white}\shortstack{\textit{Aligned fix}\\657}
& \cellcolor{rimMisaligned!25!white}\shortstack{\textbf{\textit{Ignored}}\\\textbf{1{,}170}}
& \cellcolor{rimPotential!25!white}\shortstack{\textit{Potential misalignment}\\4{,}994}
& 6{,}821 \\
\midrule
Expected to preserve
& \cellcolor{rimMisaligned!25!white}\shortstack{\textbf{\textit{Overruled}}\\\textbf{126}}
& \cellcolor{rimAligned!25!white}\shortstack{\textit{Aligned no-fix}\\188}
& \cellcolor{rimOther!15!white}\shortstack{\textit{Silent pass}\\556}
& 870 \\
\midrule
Not mentioned
& \cellcolor{rimOther!15!white}\shortstack{\textit{Unanticipated fix}\\21}
& \cellcolor{rimOther!15!white}\shortstack{\textit{Silent pass}\\49}
& \cellcolor{rimOther!15!white}\shortstack{\textit{Silent pass}\\201}
& 271 \\
\bottomrule
\textbf{Total}
& \textbf{804 (10.10\%)}
& \textbf{1{,}407 (17.67\%)}
& \textbf{5{,}751 (72.23\%)}
& \textbf{7{,}962 (100\%)} \\
\bottomrule
\end{tabular}%
}
\end{table}

\textbf{Observation 1: Resolution misalignment occurs in 60.53\% of bug reports that have definitive outcomes and are linked to player posts with expressed expectations.}
Among the 2,141 bug reports with definitive outcomes and expressed player expectations, 1,296 (60.53\%) exhibit resolution misalignment.
Of these, 1,170 (90.28\%) are classified as \textit{Ignored}, where players expect a fix but developers resolve the bug report as \textit{Works as intended} or \textit{Won't fix}.
For example, MCPE-39895\footnote{\href{https://bugs.mojang.com/browse/MCPE/issues/MCPE-39895}{\nolinkurl{bugs.mojang.com/browse/MCPE/issues/MCPE-39895}}} describes how commands containing a newline execute immediately when pasted into chat.
Developers resolve the report as \textit{Works as intended}.
However, in the post titled ``Commands with newlines should not be executed immediately when pasted into chat,'' the player requests the ability to review or edit a pasted command before it runs.\footnote{\href{https://feedback.minecraft.net/hc/en-us/community/posts/360038148972}{\nolinkurl{feedback.minecraft.net/hc/en-us/community/posts/360038148972}}}

\textbf{Observation 2: For approximately one in six bug reports that are \textit{Fixed} and have an expressed player expectation, players wanted the bug to be preserved or restored.}
Among the 783 \textit{Fixed} bug reports with an expressed player expectation, 126 (16.09\%) are classified as \textit{Overruled}.
For example, developers resolved MCPE-100021\footnote{\href{https://bugs.mojang.com/browse/MCPE/issues/MCPE-100021}{\nolinkurl{bugs.mojang.com/browse/MCPE/issues/MCPE-100021}}} as \textit{Fixed} by removing the ability to ignite campfires, candles, and TNT using a Fire Aspect book.
In the post titled ``PLESE BRING THE MCPE-100021 BACK!'' the player requests that the interaction be restored because they consider it a feature.\footnote{\href{https://feedback.minecraft.net/hc/en-us/community/posts/37701725868429}{\nolinkurl{feedback.minecraft.net/hc/en-us/community/posts/37701725868429}}}
In contrast, MCPE-65372\footnote{\href{https://bugs.mojang.com/browse/MCPE/issues/MCPE-65372}{\nolinkurl{bugs.mojang.com/browse/MCPE/issues/MCPE-65372}}} describes Netherite items repeatedly bouncing in lava and is resolved as \textit{Fixed}.
In the post titled ``Keep Netherite Bouncing in Lava,'' the player asks developers to preserve this behaviour because they enjoy it.\footnote{\href{https://feedback.minecraft.net/hc/en-us/community/posts/360071379952}{\nolinkurl{feedback.minecraft.net/hc/en-us/community/posts/360071379952}}}

\textbf{Observation 3: Players request fixes for 86.84\% of reports with \textit{Suspended} outcomes, suggesting potential misalignment.}
Of the 7,962 reports, 5,751 (72.23\%) have a \textit{Suspended} outcome: \textit{Cannot reproduce}, \textit{Incomplete}, or \textit{Awaiting response}.
For 4,994 of these reports (86.84\%), players request a fix in related posts. These are \textit{potential misalignments} as the reported issues generally remain unresolved and the absence of a definitive outcome precludes confirming misalignment.
For example, MC-82011\footnote{\href{https://bugs.mojang.com/browse/MC/issues/MC-82011}{\nolinkurl{bugs.mojang.com/browse/MC/issues/MC-82011}}} describes how the game crashes or becomes unresponsive when loading a server resource pack.
In the post titled ``Improved Resource Pack Loading for Servers,'' the player requests a smoother way to download and load the pack when joining a server.\footnote{\href{https://feedback.minecraft.net/hc/en-us/community/posts/360009438472}{\nolinkurl{feedback.minecraft.net/hc/en-us/community/posts/360009438472}}}
However, the report is marked as \textit{Incomplete}, leaving the issue unresolved without a definitive resolution decision.
For another 556 reports (9.67\%), players request that the behaviour be preserved or restored. The remaining 201 reports (3.50\%) are labelled \textit{Not mentioned}.

\begin{tcolorbox}
Confirmed resolution misalignment occurs in 1,296 of
2,141 reports (60.53\%) with definitive outcomes and
expressed player expectations, representing 16.28\%
of the bug reports that we analyzed. Another 4,994 reports (62.72\%
of the reports) exhibit potential misalignment,
pairing player fix requests with \textit{Suspended} outcomes.
\end{tcolorbox}
\subsection*{\textbf{RQ2 (Forms)} \RqTwo}
\label{sec:results-rq2}

\noindent\textbf{Approach.}
We first characterize the 1,296 confirmed misalignments by examining developer resolution decisions for \textit{Ignored} cases and player expectations (\textit{Proactive} or \textit{Reactive}) for \textit{Overruled} cases. We then examine the circumstances surrounding the 4,994 potential misalignments.

\vspace{0.25em}
\noindent\textbf{Results.}
Table~\ref{tab:ignored_overruled} shows the different forms of resolution misalignment and their prevalence. Below are our observations.

\begin{table}[t]
\centering
\caption{Confirmed and potential resolution misalignments.}
\label{tab:ignored_overruled}
\footnotesize
\renewcommand{\arraystretch}{1.15}
\setlength{\tabcolsep}{4pt}

\begin{tabular*}{\columnwidth}{@{\extracolsep{\fill}}lrr@{}}
\toprule
\textbf{Category}
& \shortstack[r]{\textbf{Number of}\\\textbf{bug reports}}
& \shortstack[r]{\textbf{Share within}\\\textbf{group (\%)}} \\
\midrule
\textbf{Confirmed misalignment} & \textbf{1,296} & \\
\multicolumn{3}{@{}l}{\textit{Ignored} cases by recorded resolution} \\
\quad Works as intended              & 1{,}116 & 95.38\% \\
\quad Won't fix                      &      54 &  4.62\% \\
\quad \textit{Total Ignored}         & 1{,}170 & 100.00\% \\
\addlinespace
\multicolumn{3}{@{}l}{\textit{Overruled} cases by player expectation} \\
\quad Reactive (expected to revert)   & 121 & 96.03\% \\
\quad Proactive (expected not to fix) &   5 &  3.97\% \\
\quad \textit{Total Overruled}        & 126 & 100.00\% \\
\midrule
\textbf{Potential misalignment} & \textbf{4,994} & \\
\multicolumn{3}{@{}l}{Fix requests by \textit{Suspended} outcome} \\
\quad Incomplete                     & 2{,}912 & 58.31\% \\
\quad Awaiting response              & 1{,}167 & 23.37\% \\
\quad Cannot reproduce               &     915 & 18.32\% \\
\quad \textit{All Suspended outcomes} & 4{,}994 & 100.00\% \\
\bottomrule
\end{tabular*}
\end{table}

\textbf{Observation 4: In 95.38\% of \textit{Ignored} cases, players request a fix, but developers classify the reported behaviour as \textit{Works as intended}.}
As Table~\ref{tab:ignored_overruled} shows, developers marked 1,116 of the 1,170 \textit{Ignored} reports (95.38\%) as \textit{Works as intended}.
For example, MC-279869\footnote{\href{https://bugs.mojang.com/browse/MC/issues/MC-279869}{\nolinkurl{bugs.mojang.com/browse/MC/issues/MC-279869}}} describes a Multishot crossbow tooltip that repeats the projectile information three times.
Developers marked the bug report as \textit{Works as intended}. However, in the post titled ``Change the duplicate flag on Multishot crossbows to a `x3','' a player requests a single projectile entry marked ``x3.''\footnote{\href{https://feedback.minecraft.net/hc/en-us/community/posts/33873289071757}{\nolinkurl{feedback.minecraft.net/hc/en-us/community/posts/33873289071757}}}

For the remaining 54 reports, the recorded resolution of \textit{Won't fix} indicates an explicit decision not to fix the behaviour, without necessarily identifying it as intended. For example, MCPE-51726\footnote{\href{https://bugs.mojang.com/browse/MCPE/issues/MCPE-51726}{\nolinkurl{bugs.mojang.com/browse/MCPE/issues/MCPE-51726}}} describes Loyalty tridents falling before returning after striking a mob, and was marked \textit{Won't fix}. In the post titled ``(Java parity) Loyalty tridents should immediately return when hitting a mob,'' the player asks for tridents in Bedrock to return as soon as they hit a mob, as they do in Java.\footnote{\href{https://feedback.minecraft.net/hc/en-us/community/posts/360073176951}{\nolinkurl{feedback.minecraft.net/hc/en-us/community/posts/360073176951}}}

\textbf{Observation 5: In 96.03\% of \textit{Overruled} cases, players ask to restore behaviour that a fix changed/removed.}
Table~\ref{tab:ignored_overruled} shows that players made such \textit{Reactive} requests in 121 of the 126 \textit{Overruled} cases. 
For example, MC-163218\footnote{\href{https://bugs.mojang.com/browse/MC/issues/MC-163218}{\nolinkurl{bugs.mojang.com/browse/MC/issues/MC-163218}}} describes how Java Edition players with toggle-sneaking enabled could remain crouched while using their inventory or a crafting table. Developers removed this behaviour and marked the report as \textit{Fixed}. 
In the post titled ``Revert bug fix MC-163218 for parity with Bedrock,'' the player requests its restoration because they relied on staying crouched to keep their name tag hidden.\footnote{\href{https://feedback.minecraft.net/hc/en-us/community/posts/38607047247245}{\nolinkurl{feedback.minecraft.net/hc/en-us/community/posts/38607047247245}}}
In the remaining five cases (3.97\%), players made \textit{Proactive} requests to preserve existing behaviour.

On the other hand, among bug reports with non-definitive resolutions, players request fixes for more than 85\% of reports in each of the three \textit{Suspended} outcomes. This proportion ranges from 85.87\% for \textit{Incomplete} to 88.32\% for \textit{Cannot reproduce}. Table~\ref{tab:ignored_overruled} shows the distribution of potential misalignments across these outcomes. 
Below, we present our main observation.

\textbf{Observation 6: More than half of the potential misalignments are due to bug reports closed as \textit{Incomplete}.}
Of the 4,994 \textit{Suspended} reports for which players request a fix, 2,912 (58.31\%) are marked \textit{Incomplete}.
For example, MCPE-92571\footnote{\href{https://bugs.mojang.com/browse/MCPE-92571}{\nolinkurl{bugs.mojang.com/browse/MCPE-92571}}} describes how shulker boxes and their contents disappeared when players entered the end portal. In the post titled ``Going through end portal destroys AND drops blocks,'' the player describes losing equipment stored in a shulker box and asks for destroyed blocks to drop as items.\footnote{\href{https://feedback.minecraft.net/hc/en-us/community/posts/360072005592}{\nolinkurl{feedback.minecraft.net/hc/en-us/community/posts/360072005592}}} The bug tracker marks MCPE-92571 as \textit{Incomplete},  leaving the issue unresolved in the bug tracker. 
Similarly, MCPE-41117\footnote{\href{https://bugs.mojang.com/browse/MCPE-41117}{\nolinkurl{bugs.mojang.com/browse/MCPE-41117}}} describes disconnections from Realms when the player switches to another window in \textit{Minecraft} Bedrock Edition. In the post titled ``Alt Tabbing on Minecraft Bedrock,'' the player asks for the game to keep running in the background so they can switch windows and stay connected.\footnote{\href{https://feedback.minecraft.net/hc/en-us/community/posts/28764758673293}{\nolinkurl{feedback.minecraft.net/hc/en-us/community/posts/28764758673293}}} A comment on the report asks whether the player had minimized the game. After about three months without a reply, the report was closed as \textit{Cannot reproduce}. In other reports, investigators needed more information or could not reproduce the problem. Some reports also state that the problem stopped occurring. These examples illustrate how bug reports may remain unresolved due to reproduction difficulties, missing information, etc. 

\begin{tcolorbox}
Players request changes to intentional behaviour in 95.38\% of \textit{Ignored} cases and the restoration of changed or removed behaviour in 96.03\% of \textit{Overruled} cases. Across each of the three \textit{Suspended} outcomes, players request a fix in more than 85\% of bug reports, indicating potential misalignment.
\end{tcolorbox}

\begin{table}[h]
\centering
\caption{Category prevalence and confirmed and potential
resolution misalignments.}
\label{tab:rq3-vgbt-misalignment}
\footnotesize
\renewcommand{\arraystretch}{1.15}
\setlength{\tabcolsep}{4pt}
\resizebox{\columnwidth}{!}{%
\begin{tabular}{@{}lrrrr@{}}
\toprule
\textbf{VGBT category}
& \shortstack{\textbf{Bug}\\\textbf{reports}}
& \shortstack{\textbf{Definitive outcomes}\\\textit{+ \textbf{expressed expectations}}}
& \shortstack{\textbf{Confirmed}\\\textbf{misalignments}}
& \shortstack{\textbf{Potential}\\\textbf{misalignments}} \\
\midrule
Non-temporal
& 4{,}248 & 1{,}528 & 934 & 2{,}268 \\
Impl.\ response
& 1{,}307 & 351 & 208 & 792 \\
Crash
& 269 & 3 & 1 & 243 \\
Other
& 597 & 29 & 21 & 488 \\
Network
& 735 & 31 & 14 & 648 \\
Sound
& 181 & 38 & 16 & 130 \\
Temporal
& 209 & 38 & 20 & 160 \\
Navigation
& 70 & 20 & 11 & 42 \\
Game balance
& 346 & 103 & 71 & 223 \\
\midrule
\textbf{Total}
& \textbf{7{,}962}
& \textbf{2{,}141}
& \textbf{1{,}296}
& \textbf{4{,}994} \\
\bottomrule
\end{tabular}%
}
\par\vspace{3pt}
\parbox{\columnwidth}{\scriptsize
}
\end{table}

\subsection*{\textbf{RQ3 (Context)}
How do resolution misalignments vary across bug categories and game editions?}
\label{sec:results-rq3}

\noindent\textbf{Approach.}
We compare confirmed and potential resolution misalignments in dataset~D3 across the VGBT categories~\cite{butt2023vgbt} assigned in Section~\ref{sec:study-design} (Step~3.2) and between the Java and Bedrock editions of \textit{Minecraft}.

\vspace{0.25em}
\noindent\textbf{Results based on VGBT bug categories.}
Table~\ref{tab:rq3-vgbt-misalignment} shows the distribution of confirmed and potential resolution misalignments across VGBT categories. Below are our observations.

\textbf{Observation 7: The \textit{Non-temporal} and \textit{Implementation response} categories account for 88.12\% of confirmed misalignments and 61.27\% of potential misalignments.}
Table~\ref{tab:rq3-vgbt-misalignment} shows that these two categories account for 1,142 of the 1,296 confirmed misalignments (88.12\%) and 3,060 of the 4,994 potential misalignments (61.27\%). These are also the two most common bug categories, accounting for 5,555 of the 7,962 bug reports (69.77\%).
For example, MC-196470 describes how pressing F1 to hide the heads-up display (HUD) also hides the player list and the debug screen, which is an  \textit{Implementation response} fault.\footnote{\href{https://bugs.mojang.com/browse/MC/issues/MC-196470}{\nolinkurl{bugs.mojang.com/browse/MC/issues/MC-196470}}} Developers marked the report as \textit{Works as intended}. In the post titled ``F1 shouldn't disable Tab player list or F3 debug menu,'' the player cites MC-196470 and asks to open either display while the HUD is hidden.\footnote{\href{https://feedback.minecraft.net/hc/en-us/community/posts/360072456052}{\nolinkurl{feedback.minecraft.net/hc/en-us/community/posts/360072456052}}}

\textbf{Observation 8: \textit{Game balance} bugs are less common but have a higher confirmed misalignment rate than \textit{Non-temporal} and \textit{Implementation response} bugs.}
Only 346 of the 7,962 bug reports (4.35\%) concern \textit{Game balance}. Of these, 103 have a definitive outcome and an expressed player expectation. We find confirmed misalignment in 71 of these 103 reports (68.93\%), compared with 61.13\% for \textit{Non-temporal} and 59.26\% for \textit{Implementation response} bugs. 
For example, a \textit{Game balance} bug (MC-97197) concerns the limit of 1,024 health points per mob.\footnote{\href{https://bugs.mojang.com/browse/MC-97197}{\nolinkurl{bugs.mojang.com/browse/MC-97197}}} Developers marked the report as \textit{Works as intended}. In the post titled ``Remove mob health limit,'' the player asks developers to remove the limit so mapmakers can give mobs more health.\footnote{\href{https://feedback.minecraft.net/hc/en-us/community/posts/360030137652}{\nolinkurl{feedback.minecraft.net/hc/en-us/community/posts/360030137652}}}

Similarly, among all reports in each bug category, we find potential misalignments in 223 of the 346 \textit{Game balance} reports (64.45\%), compared with 53.39\% for \textit{Non-temporal} and 60.60\% for \textit{Implementation response} reports.

\textbf{Observation 9: In 88.75\% of \textit{Crash} and \textit{Network} reports, players request a fix and the tracker records a \textit{Suspended} outcome.}
Table~\ref{tab:rq3-vgbt-misalignment} shows that 243 of the 269 \textit{Crash} reports (90.33\%) and 648 of the 735 \textit{Network} reports (88.16\%) have \textit{Suspended} outcomes and are linked to posts in which players request fixes. Together, these account for 891 of the 1,004 reports (88.75\%).
We review the discussions surrounding selected reports and identify two practical barriers to investigating the reported bugs: (1) obtaining the materials needed to reproduce the failure and (2) clarifying the conditions under which it occurs.
Thus, even when players explicitly request a fix, developers may lack the information needed to reproduce and investigate the reported bug.

For example, \textit{Crash} report
MCPE-52240\footnote{\href{https://bugs.mojang.com/browse/MCPE-52240}{\nolinkurl{bugs.mojang.com/browse/MCPE-52240}}}
describes Xbox crashes on the home screen.
In the post titled ``Minecraft bedrock on xbox series X CONSTANT CRASHING,'' the player asks for a fix after the game repeatedly freezes.
Comments in the bug tracker request steps to reproduce
the crash in a new world or a copy of an
affected world, seeking concrete material
for reproducing the reported failure.
The report is subsequently closed as
\textit{Cannot reproduce} after approximately
three months without a response.
Similarly, \textit{Network} report
MCPE-41117\footnote{\href{https://bugs.mojang.com/browse/MCPE-41117}{\nolinkurl{bugs.mojang.com/browse/MCPE-41117}}}
concerns disconnections from Realms when
the game window loses focus.
The linked post requests continued background
operation to maintain connectivity.\footnote{\href{https://feedback.minecraft.net/hc/en-us/community/posts/28764758673293}{\nolinkurl{feedback.minecraft.net/hc/en-us/community/posts/28764758673293}}}
In the post titled ``Alt Tabbing on Minecraft Bedrock,'' the player asks to stay connected when switching to another window.
The report is later closed as
\textit{Cannot reproduce} after approximately
three months without a response.

\vspace{0.25em}
\noindent\textbf{Results based on
game edition.}
We next examine variation between Java and Bedrock
within our \textit{Minecraft} case study.
Table~\ref{tab:rq3-edition-misalignment}
shows misalignment among reports with definitive
outcomes and expressed player expectations.
Table~\ref{tab:rq3-suspended-by-edition}
shows potential misalignment by \textit{Suspended} outcomes.


\textbf{Observation 10: The confirmed misalignment rate is 5.78 percentage points higher in Java than in Bedrock.}
Among reports with definitive outcomes and expressed player expectations, we find confirmed misalignment in 801 of the 1,274 Java reports (62.87\%) and 495 of the 867 Bedrock reports (57.09\%).
Table~\ref{tab:rq3-edition-misalignment} shows that \textit{Ignored} cases account for a larger share of confirmed misalignments in Java (92.13\%) than in Bedrock (87.27\%).
For example, Java report MC-193349\footnote{\href{https://bugs.mojang.com/browse/MC-193349}{\nolinkurl{bugs.mojang.com/browse/MC-193349}}}
concerns the exclusion of the Saturation status effect from the ``How Did We Get Here?'' advancement.
A bug tracker comment cites a release note confirming its removal from the requirements, and the report is resolved as \textit{Works as intended}.
However, the linked player post requests its inclusion because the challenge requires every status effect.\footnote{\href{https://feedback.minecraft.net/hc/en-us/community/posts/4422488662669}{\nolinkurl{feedback.minecraft.net/hc/en-us/community/posts/4422488662669}}}
This represents an \textit{Ignored} misalignment.

Although both editions have 63 \textit{Overruled} cases, these account for a larger share of confirmed misalignments in Bedrock (12.73\%) than in Java (7.87\%).
For example, Bedrock report MCPE-121628\footnote{\href{https://bugs.mojang.com/browse/MCPE-121628}{\nolinkurl{bugs.mojang.com/browse/MCPE-121628}}}
concerns baby horses, donkeys, and mules gradually increasing in size.
Developers resolve the report as \textit{Fixed}, removing this gradual growth.
However, the linked player post requests that the behaviour be restored in Bedrock and introduced in Java.\footnote{\href{https://feedback.minecraft.net/hc/en-us/community/posts/41639766642445}{\nolinkurl{feedback.minecraft.net/hc/en-us/community/posts/41639766642445}}}
This represents an \textit{Overruled} misalignment.

\textbf{Observation 11: Potential misalignments predominantly involve \textit{Incomplete} reports in Bedrock and \textit{Awaiting response} reports in Java.}
Bedrock has a 21.81 percentage point higher share of \textit{Suspended} reports than Java (81.07\% versus 59.26\%).
Table~\ref{tab:rq3-suspended-by-edition} shows that, among potential misalignments, 2,357 of the 3,324 Bedrock reports (70.91\%) are \textit{Incomplete}, whereas 948 of the 1,670 Java reports (56.77\%) are \textit{Awaiting response}.
Furthermore, \textit{Cannot reproduce} accounts for a larger share of potential misalignments in Bedrock (22.50\%) than in Java (10.00\%).

We review the discussions surrounding selected reports to understand practical barriers to obtaining the information needed to resolve the reported bugs.
For example, Bedrock report MCPE-119218\footnote{\href{https://bugs.mojang.com/browse/MCPE-119218}{\nolinkurl{bugs.mojang.com/browse/MCPE-119218}}}
concerns a crash when loading a particular Xbox world.
The reporter provides a video and answers questions but needs help supplying the affected world file.
A moderator explains that transferring the world requires uploading it to a Realm and downloading it on another supported device.
The report is subsequently closed as \textit{Incomplete} after an unanswered follow-up.
In Java, the information needed to reproduce a bug may become outdated as the game evolves.
For example, in report MC-178886,\footnote{\href{https://bugs.mojang.com/browse/MC-178886}{\nolinkurl{bugs.mojang.com/browse/MC-178886}}}
the reporter provides a seed and coordinates for an incorrectly generated ruined portal.
A subsequent reply indicates that portal generation has changed and requests a new affected location.
The report is recorded as \textit{Awaiting response}.
These examples illustrate how platform-specific file transfer procedures and changes in game behaviour can hinder bug investigations.

\begin{table}[t]
\centering
\caption{Resolution misalignment by \textit{Minecraft} edition.}
\label{tab:rq3-edition-misalignment}
\footnotesize
\renewcommand{\arraystretch}{1.25}
\setlength{\tabcolsep}{5pt}
\begin{tabular*}{\columnwidth}{@{\extracolsep{\fill}}lrr@{}}
\toprule
\textbf{Measure} & \textbf{Java} & \textbf{Bedrock} \\
\midrule
Ignored   & 738 (92.13\%) & 432 (87.27\%) \\
Overruled & 63 (7.87\%)   & 63 (12.73\%) \\
\midrule
\textbf{Total misaligned} & \textbf{801} 
& \textbf{495} \\
\bottomrule
\end{tabular*}
\end{table}

\begin{table}[t]
\centering
\caption{Potential misalignments by \textit{Minecraft} edition.}
\label{tab:rq3-suspended-by-edition}
\footnotesize
\renewcommand{\arraystretch}{1.25}
\setlength{\tabcolsep}{4pt}
\begin{tabular*}{\columnwidth}{@{\extracolsep{\fill}}lrr@{}}
\toprule
\textbf{Measure} & \textbf{Java} & \textbf{Bedrock} \\
\midrule
Awaiting response & 948 (56.77\%) & 219 (6.59\%) \\
Incomplete        & 555 (33.23\%) & 2{,}357 (70.91\%) \\
Cannot reproduce  & 167 (10.00\%) & 748 (22.50\%) \\
\midrule
\textbf{Total potential misalignments} & \textbf{1{,}670}
& \textbf{3{,}324} \\
\bottomrule
\end{tabular*}
\end{table}

\begin{tcolorbox}
With respect to bug categories, \textit{Non-temporal} and \textit{Implementation response} bugs account for most confirmed and potential misalignments, although \textit{Game balance} bugs have a higher confirmed misalignment rate. Potential misalignments occur in 88.75\% of \textit{Crash} and \textit{Network} reports.
With respect to game editions, the confirmed misalignment rate is 5.78 percentage points higher in Java than in Bedrock. Potential misalignments predominantly involve \textit{Incomplete} reports in Bedrock and \textit{Awaiting response} reports in Java.
\end{tcolorbox}
\section{\tool: \underline{M}isalignment
\underline{I}dentification from \underline{S}ignals,
\underline{F}eedback, and \underline{I}ssue
\underline{T}rackers}
\label{sec:drift}

Section~\ref{sec:results} shows that resolution misalignment
is common across bug
categories and \textit{Minecraft} editions. 
To help developers anticipate such misalignments, we propose \tool{}, an approach for inferring and predicting player expectations. 

\subsection{Approach}

\begin{figure}[t]
    \centering
    \includegraphics[
        width=0.9\columnwidth,
        clip
    ]{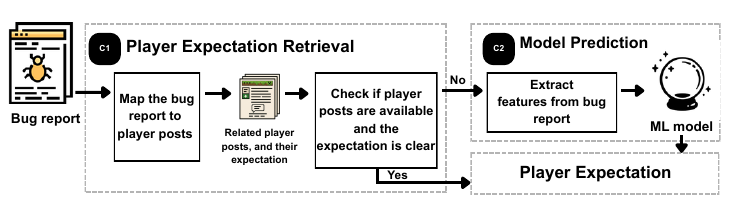}
    \caption{Overview of how a bug report is expected to be handled by \textsc{\tool}.}
    \label{fig:drift-architecture}
\end{figure}

\tool{} supports developers' bug triaging decisions by providing additional signals about player expectations.
As shown in Fig.~\ref{fig:drift-architecture}, \tool{} consists of two complementary components: C1 infers player expectations for bug reports from available player posts, while C2 predicts them from the bug report when C1 cannot infer a clear expectation.

\textbf{(C1) Players' Expectation Inference:}
Given a bug report, \tool{} uses the mapping approach described in Section~\ref{sec:rq3-pipeline} to retrieve related player posts available before developers finalize the resolution of the bug report. It then applies the LLM-based classification approach described in Section~\ref{sec:rq1-pipeline} (Step~2.2) to infer the resolution expectation expressed in each post: \textit{Expected to fix}, \textit{Expected to preserve}, and \textit{Not mentioned}. 
If a bug report may be linked to multiple player posts, \tool{} aggregates their labels through majority voting to determine the overall player expectation associated with the bug report.

\textbf{(C2) Players' Expectation Prediction:}
Related player posts may not be available before developers determine its resolution outcome.
Even when player posts exist, C1 may fail to infer a clear resolution expectation, either because the resulting label is \textit{Not mentioned} or because majority voting results in a tie.
In either case, \tool{} adopts a just-in-time prediction approach~\cite{mcintosh2018fix} using a machine learning model trained on historical bug reports and their associated player expectations to predict the resolution expectation of a given bug report, i.e., C2.
C2 extracts ten tabular features capturing report structure, text length, and game edition, and uses text embeddings of bug report titles and descriptions to capture their semantic information.
It excludes features such as attachments and affected versions, as they may be added or modified throughout the bug report lifecycle.
A detailed description of these features is available in our Online Appendix.\textsuperscript{\ref{fn:data}}  
We formulate C2 as a binary classification task, treating \textit{Expected to preserve} as the positive class, following common practice in imbalanced classification to emphasize minority-class performance~\cite{guo2008class,he2009learning}.

\subsection{Evaluation}

Of the 7,962 bug reports mapped to player posts in Section~\ref{sec:results}, we exclude those with a player expectation of \textit{Not mentioned}, leaving 7,691 bug reports.
To ensure complete calendar years, we further exclude 417 reports created before~2014, resulting in 7,274 bug reports spanning January 2014--December 2025.
To simulate the prediction setting described in C2, we train models on accumulated historical bug reports and test them on reports created in the subsequent year.
We focus on the five most recent annual evaluation periods (2021--2025) to reflect contemporary game development practices and player expectations.
For each evaluation period, we train multiple model configurations using different model architectures, text embedding techniques, and class-imbalance handling strategies.
Details of the model configurations and model selection results are available in our Online Appendix.\textsuperscript{\ref{fn:data}}

We randomly sample 50 bug reports from each year's test set, yielding 250 bug reports.
The first author manually annotates the player expectation for each sampled report following the guidelines described in Sections~\ref{sec:rq1-pipeline} and~\ref{sec:rq3-pipeline}.
Using these human-annotated labels as ground truth, we select the model configuration with the highest mean F1-score across the five annual evaluation periods. The selected configuration combines
\texttt{nomic-embed-text-v1.5} with \texttt{XGBoost}.
With the selected model configuration for C2, we evaluate three approaches: (i) inference only (C1), (ii) prediction only (C2), and (iii) \tool{}, which combines C1 and C2.
We evaluate all three approaches using accuracy, precision, recall, F1-score, and Matthews correlation coefficient (MCC)~\cite{matthews1975comparison}.
Given the class imbalance, we focus on F1-score (\(0\) to \(1\)) and MCC (\(-1\) to \(1\)), with higher values indicating better classification performance.

Table~\ref{tab:misfit-performance} presents the mean performance of \tool{} and the two baselines across the five annual evaluation periods.
By combining C1 and C2, \tool{} outperforms both baselines in terms of mean F1-score and MCC.
Specifically, \tool{} achieves a mean F1-score of 0.569, compared with 0.236 for C1 and 0.457 for C2, and a mean MCC of 0.549, compared with 0.251 for C1 and 0.409 for C2. This demonstrates the benefit of combining player expectation inference and prediction.

\begin{table}[t]
\centering
\caption{Mean Performance of \tool{} and the Baselines Across Annual Evaluation Periods.}
\label{tab:misfit-performance}
\footnotesize
\setlength{\tabcolsep}{4pt}
\resizebox{\columnwidth}{!}{%
\begin{tabular}{lccccc}
\toprule
\textbf{Approach} &
\textbf{Mean Acc.} &
\textbf{Mean Prec.} &
\textbf{Mean Rec.} &
\textbf{Mean F1} &
\textbf{Mean MCC} \\
\midrule
Inference only (C1)  & 0.880 & 0.567 & 0.152 & 0.236 & 0.251 \\
Prediction only (C2) & 0.868 & 0.543 & 0.451 & 0.457 & 0.409 \\
\tool{} (C1 + C2) & \textbf{0.896} & \textbf{0.713} &
\textbf{0.554} & \textbf{0.569} & \textbf{0.549} \\
\bottomrule
\end{tabular}%
}
\end{table}

\subsection{Practical Utility}
\noindent Below, we illustrate how \tool{} could support developers.

\subsubsection*{Anticipating resolution misalignments}
For MCPE-232059,\footnote{\href{https://bugs.mojang.com/browse/MCPE/issues/MCPE-232059}{\nolinkurl{bugs.mojang.com/browse/MCPE/issues/MCPE-232059}}} C1 infers \textit{Expected to fix} from a player post requesting improvements to the copper spear's damage and cooldown.\footnote{\href{https://feedback.minecraft.net/hc/en-us/community/posts/42231132770317}{\nolinkurl{feedback.minecraft.net/hc/en-us/community/posts/42231132770317}}}
Developers subsequently resolved the bug report as \textit{Works as intended}, resulting in an \textit{Ignored} misalignment.
Conversely, for MCPE-190572,\footnote{\href{https://bugs.mojang.com/browse/MCPE/issues/MCPE-190572}{\nolinkurl{bugs.mojang.com/browse/MCPE/issues/MCPE-190572}}} C1 infers \textit{Expected to preserve} from a player post requesting that sprinting through water remain faster than swimming.\footnote{\href{https://feedback.minecraft.net/hc/en-us/community/posts/36228511627533}{\nolinkurl{feedback.minecraft.net/hc/en-us/community/posts/36228511627533}}}
Developers resolved the report as \textit{Fixed}, resulting in an \textit{Overruled} misalignment.
In both cases, \tool{} could have informed developers of player expectations.

\subsubsection*{Identifying reports that warrant further investigation}
MCPE-218674\footnote{\href{https://bugs.mojang.com/browse/MCPE/issues/MCPE-218674}{\nolinkurl{bugs.mojang.com/browse/MCPE/issues/MCPE-218674}}} reports that Vibrant Visuals does not appear and was closed as \textit{Incomplete} due to missing bug reproduction steps.
C2 predicts \textit{Expected to fix}, consistent with a player post published 45 days later.\footnote{\href{https://feedback.minecraft.net/hc/en-us/community/posts/37524959885837}{\nolinkurl{feedback.minecraft.net/hc/en-us/community/posts/37524959885837}}}
This prediction could have prompted developers to request additional diagnostic information.
Similarly, MCPE-224512,\footnote{\href{https://bugs.mojang.com/browse/MCPE/issues/MCPE-224512}{\nolinkurl{bugs.mojang.com/browse/MCPE/issues/MCPE-224512}}} concerning delayed camera movement on mobile devices, was resolved as \textit{Cannot reproduce}.
C1 retrieves a player post describing the issue on an Oppo A3x and infers \textit{Expected to fix}.\footnote{\href{https://feedback.minecraft.net/hc/en-us/community/posts/40294995830285}{\nolinkurl{feedback.minecraft.net/hc/en-us/community/posts/40294995830285}}}
The additional device information could have guided further reproduction attempts.

\subsection{Opportunities for Improvement}
We examine the 26 bug reports misclassified by \tool{} across C1 and C2 (eight false positives and 18 false negatives).
Two authors independently analyze the reports and linked player posts using open coding~\cite{seaman1999qualitative}, achieving a Cohen's $\kappa$ of 0.846. After resolving disagreements, we find that among the false positives, seven lack clear preservation cues and one contains ambiguous wording about restoring earlier behaviour.
Among the false negatives, nine lack clear preservation cues, six suggest fixes despite preservation expectations in linked player posts, and three contain preservation cues overlooked by \tool{}.
Further details are provided in our Online Appendix.\textsuperscript{\ref{fn:data}} Overall, 16 reports (61.5\%) lack clear preservation cues. Structured reporting templates and automated follow-up questions could clarify previous game behaviour and players' preferred resolutions, potentially improving \tool{}'s predictions.

\begin{tcolorbox}
By combining player expectation inference and prediction, \tool{} outperforms both components individually, achieving a mean F1-score of 0.569 and a mean MCC of 0.549.
\tool{} could help developers anticipate resolution misalignments.
\end{tcolorbox}
\section{Implications}

\noindent\textbf{Video game developers may review player posts to understand which behaviours that players want fixed, kept, or restored.}
Observations~1 and~4 show that most confirmed misalignments are \textit{Ignored} cases, predominantly resolved as \textit{Works as intended}.
Observations~2 and~5 show that most \textit{Overruled} cases involve requests to restore buggy behaviour that a fix changed or removed.
During triage, \tool{} could help developers consider player expectations alongside game design goals and technical constraints.

\noindent\textbf{Moderators of bug trackers may use player feedback to supplement missing diagnostic information.}
Observations~3, 6, and~9 show that players frequently request fixes for \textit{Suspended} reports.
In a supplementary analysis, we use \texttt{ImproBR}~\cite{akyol2026improbr} to identify three bug report components: observed behaviour, expected behaviour, and steps to reproduce.
Among the 8,237 matched reports, only 12.57\% of \textit{Suspended} reports contain all three components, compared with 23.42\% of \textit{Not fixed} and 40.70\% of \textit{Fixed} reports.
We observe similar patterns across all 142,404 bug reports.
Furthermore, among the 250 manually annotated reports, 44.67\% of the 150 potential misalignments correctly identified by \tool{} lack detectable reproduction steps.
Details are available in our Online Appendix.\textsuperscript{\ref{fn:data}}
Integrating tools such as \texttt{ImproBR} into bug trackers could thus help moderators identify missing diagnostic information and automatically request relevant details from reporters.
Moderators could also use \tool{} to retrieve related player posts containing additional diagnostic information, such as game versions and actions preceding~a~crash.

\noindent\textbf{Researchers may extend resolution misalignment analysis to account for technical effort.}
Observation~11 highlights differences in \textit{Suspended} outcomes across editions, while our qualitative analysis illustrates how platform-specific constraints can complicate bug reproduction.
Fix effort also varies considerably.
For example, the proposed fix for three stray pixels (MC-229831) required editing a single image file.\footnote{\href{https://bugs.mojang.com/browse/MC/issues/MC-229831}{\nolinkurl{bugs.mojang.com/browse/MC/issues/MC-229831}} and \href{https://bugs.mojang.com/browse/MC-268376}{\nolinkurl{bugs.mojang.com/browse/MC-268376}}}
In contrast, MC-197855 was resolved as \textit{Won't fix}, with a discussion indicating that addressing it would require a broader rewrite of the networking implementation.\footnote{\href{https://bugs.mojang.com/browse/MC-197855}{\nolinkurl{bugs.mojang.com/browse/MC-197855}} and \href{https://mojira.dev/MC-197855}{\nolinkurl{mojira.dev/MC-197855}}}
Building on the \textit{Resolution Intent Matrix} and \tool{}, researchers could use code changes and developer work logs to examine how reproduction and fix effort relate to resolution misalignments across bug categories and game editions.
Such insights could help developers balance player expectations and technical effort during triage.
\section{Threats to Validity}
\label{sec:threats}

\subsubsection*{\textbf{Construct Validity}}
Since \textit{Minecraft} is closed-source, we lack access to internal communications and source code. The public bug tracker may not fully capture the rationale behind developers' decisions, including fix feasibility, architectural costs, and other constraints. Nevertheless, recorded resolutions and developer comments allow us to quantify and characterize resolution misalignments. We classify bug reports with \textit{Suspended} outcomes (i.e., \textit{Cannot reproduce}, \textit{Incomplete}, or \textit{Awaiting response}) as potential resolution misalignments when the corresponding player posts request a fix. Since these outcomes do not establish developers' resolution intent, we distinguish potential misalignments from confirmed misalignments, where a definitive outcome (\textit{Fixed} or \textit{Not fixed}) conflicts with an expressed player expectation.

\subsubsection*{\textbf{Internal Validity}} Following prior software engineering studies~\cite{hou2024llmse,he2026llm,ahmed2025can}, we use LLM-based annotation (Sections~\ref{sec:rq1-pipeline} and~\ref{sec:rq2-pipeline}). 
Since LLM outputs may be sensitive to prompt wording and model versions, we use fixed prompts, explicit class definitions, structured decision rules~\cite{mu-etal-2024-navigating}, and prompt-engineering techniques~\cite{kojima2022zeroshot,wei2022chainofthought,wang2024prompt}. All prompts and prompt engineering information are disclosed in our replication package. To validate the labels, two authors independently annotate
random samples and resolve disagreements to establish ground truth for each classification task. Agreement between the two annotators before consensus is substantial, with Cohen's $\kappa$ ranging from 0.654 to 0.725. We assess model--model and model--human agreement using Cohen's $\kappa$. We select \texttt{GPT-4o-mini}, which achieves model--human agreement scores of 0.761, 0.765, and 0.732, outperforming \texttt{GPT-5.4-mini} in all three tasks. 
To map bug reports to player posts (Section~\ref{sec:rq3-pipeline}), we build on Haering et al.'s approach for linking app reviews to bug reports~\cite{haring2021automatically}, extending it with an LLM-based selection step to filter candidate matches.

\subsubsection*{\textbf{External Validity}}
Our study focuses on \textit{Minecraft}, a commercial sandbox game, offering opportunities for future validation across open-source games and other game genres. However, \textit{Minecraft} shares several characteristics with other continuously evolving games, including a large player community, frequent releases, and ongoing maintenance across multiple platforms. Its publicly accessible player-feedback and bug-reporting platforms also provide a setting for examining resolution misalignment. The \textit{Resolution Intent Matrix} and \tool{} could be applied to other games with comparable data sources. 
Our replication package includes the codebase for replicating and extending the proposed approach.

\section{Related Work}
\label{sec:related}

\subsubsection*{\textbf{Bug Report Mining and Triage}}Issue trackers contain diverse maintenance and evolution tasks, such as bug reports, feature requests, and enhancements. Several studies use issue-report information to distinguish bug reports from non-bug reports~\cite{antoniol2008bugorenhancement,herzig2013notabug,pingclasai2013classifying,zhou2016combining,herbold2020feasibility}. 
For example, Antoniol et al.~\cite{antoniol2008bugorenhancement} used textual information from issue reports in \textit{Mozilla}, \textit{Eclipse}, and \textit{JBoss} to identify bugs among other requirements.
However, in video games, the notion of a bug is more nuanced because it is shaped by player expectations and experience.
\textit{Our study investigates bug resolution expectations primarily from the player perspective.}

Prior work used bug-report information for triaging tasks, including severity prediction~\cite{lamkanfi2010severity,tian2012severity}, prioritization~\cite{xuan2012developer,huang2022bugpriority,weeraddana2025crash}, and bug assignment~\cite{shokripour2015time,anvik2006automating,alkhazi2020learning,baysal2009bug}. Other studies examine resolution dynamics, such as time to resolution~\cite{vieira2022fixing,pope2025destiny}, resolution decision prediction~\cite{pope2025destiny,arshad2021resolution,guo2010fixed}, and bug reopening~\cite{zimmermann2012reopened}. For example, Arshad et al.~\cite{arshad2021resolution} predicted resolution decisions using a convolutional neural network, achieving an average accuracy of 78.65\%.
However, most prior work does not examine video game defects or how user perceptions relate to developer resolution decisions. Although Weeraddana et al.~\cite{weeraddana2025crash} studied crash-bug prioritization in video games, their approach does not incorporate player-facing information.
\textit{Our study proposes \tool, an approach that provides an early signal of players' expectations during triage (Section~\ref{sec:drift}).}


\subsubsection*{\textbf{User Feedback and Expectation}} User feedback appears in app stores, community platforms, and forums, and can include bug reports, feature requests, user experiences, release-planning cues, and references to bug reports~\cite{iacob2013retrieving,chen2014arminer,gu2015parts,pagano2013userfeedback}. Prior studies have classified app reviews into categories such as bug reports and feature requests~\cite{maalej2015bugreport,panichella2015howcani,guzman2015ensemble,villarroel2016release,disorbo2016what}.
For example, Maalej et al.~\cite{maalej2015bugreport} trained classifiers using textual and metadata features and found that gaming app reviews are difficult to classify because the boundary between bugs and features is often unclear. However, these studies primarily focus on mobile app reviews rather than player discussions about video game bugs. \textit{Our study prompts an LLM to detect such discussions while accounting for their impact on player experience (Section~\ref{sec:rq1-pipeline}).}

Other work has examined how user feedback supports prioritization and traceability. 
Malgaonkar et al.~\cite{malgaonkar2022prioritizing} prioritized informative app reviews using entropy, \texttt{TF-IDF}, and sentiment-based signals to estimate request urgency. 
However, their priority labels were assigned by authors and university-affiliated SE participants rather than derived from developer decisions, whereas our study examines video-game bug reports from both players' and developer perspectives (Section~\ref{sec:examples}). 
Haering et al.~\cite{haring2021automatically} proposed \texttt{DeepMatcher}, which links problem reports in app reviews to related bug reports in issue trackers, achieving a hit ratio of 0.71 and a mean average precision of 0.55. 
\textit{Our study extends this line of work with an LLM-based refinement layer for linking player posts to bug reports (Section~\ref{sec:rq3-pipeline})}.

\subsubsection*{\textbf{Feedback Sentiment}}
Prior studies also examined sentiment in feedback from video game players~\cite{livingston2011impact,zhu2014nouns,steam_genre_sentiment_2023,game_experience_reviews,ghitaly_game_reviews,esports_absa,coronado2024reviewbombing,zhang2022patches,rajapakshe2019playerfeedback} and other software users~\cite{guzman2014how}. 
For example, Guzsvinecz et al.~\cite{steam_genre_sentiment_2023} analyzed 35.9 million Steam\footnote{Steam is a digital video game distribution platform where players can purchase, play, and review games.} reviews, and found that most reviews are positive.
While prior work focuses on positive and negative sentiment toward games or features, sentiment alone may not capture player expectations.
\textit{Thus, we infer players' bug resolution expectations from feedback posts  (Section~\ref{sec:rq1-pipeline}).}


\section{Conclusion}
\label{sec:conclusion}

We examine resolution misalignments between player expectations and developer decisions in \textit{Minecraft}, analyzing 7,962 bug reports linked to 3,972 player posts. 
Among the 2,141 reports with definitive outcomes and expressed player expectations, 60.53\% exhibit confirmed misalignment, of which 90.28\% involve fix requests that developers decline. 
Furthermore, 86.84\% of reports with \textit{Suspended} outcomes indicate potential misalignment. 
We observe variation in misalignment across bug categories and game editions and propose \tool{} to help developers account for player expectations during bug triage.

\section{Data Availability}
To support reproducibility, our dataset, scripts, and the \tool source code are publicly available.\textsuperscript{\ref{fn:data}}

\bibliographystyle{IEEEtran}
\bibliography{refs}

\end{document}